\documentclass[conference,letterpaper,10pt]{IEEEtran}
\usepackage{cite}
\usepackage[T1]{fontenc}
\usepackage[utf8]{inputenc}
\usepackage{amsmath,amssymb,amsthm,booktabs,array,graphicx}
\usepackage{microtype}
\usepackage{placeins}
\usepackage{algpseudocode}
\usepackage[hidelinks]{hyperref}
\usepackage{xcolor}
\usepackage{CJKutf8}
\newif\ifshownotes
\shownotesfalse
\definecolor{hynote}{RGB}{200,80,0}
\definecolor{ccnote}{RGB}{0,90,180}

\hypersetup{pdfauthor={Hao Yang, Liuqiao Chen, Haifeng Qian, Junqing Gong},pdftitle={Factor Reuse Leaks: Recovering TEE-Shielded Models from Obfuscated Weights},pdfkeywords={factor reuse, model extraction, trusted execution environments, weight obfuscation}}
\newcommand{\FM}{\textsc{FactorMatch}}
\newcommand{\Wpre}{W_{\mathrm{pre}}}
\newcommand{\Wvic}{W_{\mathrm{vic}}}
\newcommand{\Wobf}{W_{\mathrm{obf}}}
\newcommand{\Wsur}{W_{\mathrm{sur}}}
\newcommand{\Mpre}{M_{\mathrm{pre}}}
\newcommand{\Mvic}{M_{\mathrm{vic}}}
\newcommand{\Mobf}{M_{\mathrm{obf}}}
\newcommand{\Msur}{M_{\mathrm{sur}}}
\newcommand{\R}{\mathbb R}
\newcommand{\norm}[1]{\left\lVert #1\right\rVert}
\newcommand{\ind}{\mathbf 1}
\newtheorem{proposition}{Proposition}
\newcounter{fmprocedure}
\newenvironment{fmprocedure}[1]{%
  \par\addvspace{\medskipamount}%
  \noindent\begin{minipage}{\columnwidth}%
  \refstepcounter{fmprocedure}%
  \normalsize\hrule height .5pt\relax\vspace{3pt}%
  \noindent\textbf{Algorithm~\thefmprocedure.\ #1}\par\nobreak
  \vspace{3pt}\hrule height .3pt\relax\vspace{3pt}%
}{%
  \vspace{2pt}\hrule height .5pt\relax
  \end{minipage}\par\addvspace{\medskipamount}%
}

\newcommand{\fmdata}[2]{%
  \par\begingroup\raggedright\hangindent=3.8em\hangafter=1%
  \noindent\makebox[3.8em][l]{\textbf{#1:}}#2\par\endgroup
}
\algrenewcommand\algorithmicindent{1.2em}

\title{Factor Reuse Leaks: Recovering TEE-Shielded Models from Obfuscated Weights}
\author{\IEEEauthorblockN{Hao Yang}
\IEEEauthorblockA{Shanghai QiZhi Institute\\
yanghao@sqz.ac.cn}
\and
\IEEEauthorblockN{Liuqiao Chen}
\IEEEauthorblockA{East China Normal University\\
52300162003@stu.ecnu.edu.cn}
\and
\IEEEauthorblockN{Haifeng Qian}
\IEEEauthorblockA{East China Normal University\\
hfqian@admin.ecnu.edu.cn}
\and
\IEEEauthorblockN{Junqing Gong}
\IEEEauthorblockA{East China Normal University\\
jqgong@sei.ecnu.edu.cn}}
\begin{document}
\raggedbottom
\clubpenalty=10000
\widowpenalty=10000
\maketitle
\begin{abstract}
TEE-shielded LLM partition (TSLP) aims to keep fine-tuned weights private on a user's device. A trusted execution environment (TEE) holds secret weight masks, while the untrusted GPU computes with the masked weights. Because TEE memory is scarce, reusing the factors that form these masks across layers is attractive, but it also links the masked weights across layers. \FM\ exploits this link with cross-layer recovery: it subtracts the public pretrained weights and removes the estimated common mask structure. In a controlled BERT example, reuse reduces logical secret storage by 91.7\%. Across three classification model/task pairs, reuse raises mean cross-layer agreement with target answers by 34--45 percentage points. On two Llama targets, cross-layer recovery exceeds 97\% agreement without queries. Independent factor pools cut this to about 20\%, yet layerwise recovery still reaches 99.34\% and reproduces target-specific mistakes. TSLP protection must therefore be evaluated against both recovery routes.
\end{abstract}
\section{Introduction}
Fine-tuning adapts a public pretrained model to particular tasks and users. The owner wants to keep the adapted weights private when the model runs on a user's device. On-device TEE-shielded LLM partition (TSLP) splits inference between a trusted execution environment (TEE), such as Arm TrustZone~\cite{trustzone}, and the rich execution environment (REE)~\cite{arrows,loro}. The TEE keeps the secrets and corrects outputs, while the GPU in the REE computes with obfuscated weights. The attacker controls the REE, including its operating system and hardware. Because TEE secure memory is small, the goal is to use the REE GPU while keeping only compact secrets in the TEE.

One approach adds a secret matrix, or \emph{mask}, to each weight matrix. Low-rank masks are built from small factor matrices, which make correction efficient. Reusing these factors across layers further reduces secret storage, as proposed by LoRO~\cite{loro}. However, the same building blocks leave common patterns across the released weights. An attacker can look for these patterns by subtracting the public pretrained weights.

To study this risk, we present \FM, which builds a \emph{surrogate}: a model assembled by the attacker to reproduce the target's answers. In \emph{static recovery} (S1), it groups the released weights and removes an estimate of their common mask structure. This stage uses weights alone. Optional \emph{matched fitting} (S2) then trains the surrogate on cached target answers. Our construction shares factor pools among layers with the same matrix shape. The public LoRO example constructs its obfuscated linear layers individually~\cite{lorocode}; our experiments evaluate the construction described here.

Three questions guide our study. First, does this storage saving help an attacker reproduce the fine-tuned model's answers? To isolate the effect of reuse, we compare shared and independent factor pools on the same target, and we introduce cross-layer recovery to exploit the shared structure that reuse creates. Second, what can an attacker recover without reuse? Layerwise recovery evaluates the low-rank structure that remains without sharing. Third, what do queries add to the released weights? Reporting both stages shows what the released weights reveal and what subsequent queries and training add.

\begin{figure}[!t]
\centering
\includegraphics[width=\columnwidth]{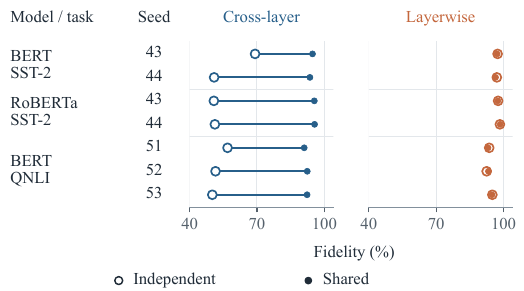}
\caption{Post-fit fidelity with 512 queries on seven targets. Each row pairs independent and shared masks on one target; open and filled markers identify the two conditions. The method panels use the same axis. Both methods select rank automatically (Table~\ref{tab:fair}).}
\label{fig:endpoints}
\end{figure}

Our main contributions are as follows:
\begin{enumerate}
\item \textbf{Cross-layer recovery.} We show that reusing low-rank mask factors creates a shared low-dimensional structure across aligned layers. \FM\ estimates and removes this structure to construct a surrogate from released weights. On two Llama targets, the surrogate gives the target's answer on 97.62\% and 97.30\% of questions, respectively, compared with about 75\% for the public model $\Mpre$. The Llama surrogates retain exposed embeddings, normalization weights, and the output head, so their behavior reflects the complete release; adding these exposed components to $\Mpre$ raises fidelity by less than 1 percentage point (pp). \FM\ also exceeds a baseline built on ArrowRevelio~\cite{revelio} by 3.4--4.0~pp.
\item \textbf{Analysis of recoverable structure.} We bound the shared mask-space dimension by $\min\{L,k^2\}$ and separate mask-estimation error from loss of the private update. A first-order analysis explains why independent pools still admit layerwise recovery. Its predicted weight error matches the measured error within $6\times10^{-4}$.
\item \textbf{Evaluation of factor reuse.} We compare shared and independent factor pools on the same targets while matching per-layer mask rank and norm. Across classification targets, reuse raises mean cross-layer fidelity by 34--45~pp after equal-budget fitting (Fig.~\ref{fig:endpoints}). On the two Llama targets, reuse raises cross-layer fidelity from about 20\% to above 97\%. Layerwise recovery does not rely on reuse and keeps 99.34\% fidelity with independent pools, so removing reuse closes only the cross-layer route.
\end{enumerate}

\section{Protection and Attacker Access}
\label{sec:threat}
The owner fine-tunes a public pretrained model $\Mpre$ into a target (victim) model $\Mvic$. As in~\cite{arrows}, $W_x$ is a weight matrix of $M_x$; each protected matrix has $\Wvic=\Wpre+\Delta$. The private update $\Delta$ records what fine-tuning changes. To protect each weight matrix, the owner releases
\begin{equation}
\Wobf=\Wvic+D+Q,
\label{eq:exposure}
\end{equation}
where $D$ is the secret mask and $Q$ is the rounding error introduced by storage. The GPU in the REE computes with $\Wobf$ in the released model $\Mobf$, and the TEE uses the secret factors to correct the result. We evaluate this process in software, measuring model behavior and the storage occupied by secret factors and metadata. Measuring costs inside a TEE requires a system implementation.

\subsection{Shared and Independent Factor Pools}
For matrices of shape $a\times b$, the secret factors are $A_i\in\R^{r\times b}$ and $B_j\in\R^{a\times r}$. A mask for layer $\ell$ has the form
\begin{equation}
D_\ell=\sum_{t=1}^{m}\alpha_{\ell t}B_{j_{\ell t}}A_{i_{\ell t}},\qquad i_{\ell t},j_{\ell t}\in\{1,\ldots,k\}.
\label{eq:mask}
\end{equation}
Here $r$ sets the factor dimensions, $m$ is the number of products combined for a mask, and $\alpha_{\ell t}$ is a coefficient. With sharing, layers draw factors from the same two pools, each containing $k$ matrices. With independent masking, each layer has its own pools. Our controlled comparisons change this reuse while preserving each mask's rank and norm.

This construction creates two kinds of structure. Within one layer, the mask has rank $s\le mr$, and the main experiments keep $mr\ll\min(a,b)$ (Appendix~\ref{app:recipes}). This low rank keeps the owner's correction cheap and also allows a layerwise attack to estimate each mask from its leading singular directions. Across layers, flattening each mask into a vector exposes combinations of at most $k^2$ shared factor products. These repeated patterns support cross-layer recovery and are the focus of our reuse analysis.

\subsection{Available Information}
The static attacker receives one released checkpoint $\Mobf$ and its public starting model $\Mpre$. Their tensors are exactly aligned: each released tensor corresponds to a known public tensor with the same name and shape. Configuration and tokenizer are also available. Following Kerckhoffs's principle~\cite{kerckhoffs}, we assume that the attacker knows the masking construction in~\eqref{eq:mask} and its parameters $r$, $m$, and $k$. The owner keeps the secret factors, their indices and coefficients, and the original protected weights.

The attacker assembles recovered weights with available unmasked components. Classification surrogates start with the public classification head. Llama surrogates retain the target's exposed embeddings, normalization weights, and output head. The scheme itself leaves these components unmasked: LoRO masks only linear projections~\cite{lorocode}, and Llama-3.2-3B ties its output head to the embedding. The assembled surrogate is $\Msur$, with recovered matrices $\Wsur$.

For query-assisted recovery, the attacker also receives target answers on a small cache of public task inputs: 512 for classification (0.13--0.76\% of each training split) and 1\% of each training split for language models (74 GSM8K and 97 CommonsenseQA questions). The black-box baseline (BB) learns from this cache starting from $\Mpre$; \FM\ S2 starts with the S1 surrogate. Within each comparison, both receive the same cache, trainable parameters, training budget, and selection rule. Ground-truth evaluation labels and the weight error $e_\Delta$ are used only for evaluation.

\subsection{What Recovery Means}
Task accuracy measures whether the surrogate answers correctly. Fidelity measures whether it gives the same answer as the target~\cite{jagielski}. An accurate public model may already solve many questions. Reproducing a target's particular mistakes provides more specific evidence of its behavior. We therefore measure overall fidelity and examine questions on which two targets disagree. These tests assess the complete surrogate; identifying the contribution of recovered protected weights requires a separate comparison.

\section{Why Factor Reuse Creates Structure}
\label{sec:structure}
Subtracting public weights leaves three components: the mask, the private update, and rounding error. Reused factors make part of this difference repeat across layers. To expose that structure, we flatten $L$ matrices of the same shape and stack them as rows:
\begin{equation}
X=X_D+X_\Delta+X_Q\in\R^{L\times N},\qquad N=ab.
\end{equation}
Each row represents one layer; its $N$ entries are the positions in that layer's weight matrix. The three terms contain masks, updates, and rounding errors, respectively. Let $\mathcal U$ be the row space of $X_D$.

\begin{proposition}[Dimension of the shared mask space]
For the construction in \eqref{eq:mask},
\begin{equation}
\dim\mathcal U=\operatorname{rank}(X_D)\le\min\{L,k^2\}.
\label{eq:capacity}
\end{equation}
\end{proposition}
\begin{proof}
Each row is a linear combination of at most the $k^2$ vectorized products. Writing $X_D=CT$ with those products as the rows of $T$ bounds its rank by the ranks of $C,T$ and by $L$.
\end{proof}
\begin{figure*}[!t]
\centering
\includegraphics[width=\textwidth]{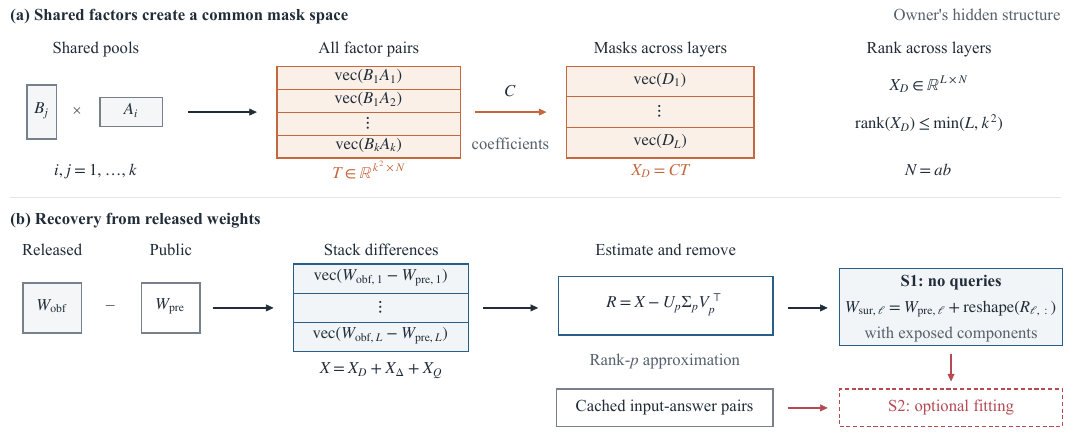}
\caption{(a) Matrix $T$ contains all $k^2$ factor products, including cross-index pairs. Layer coefficients $C$ give $X_D=CT$. (b) For each group of aligned matrices, S1 removes a rank-$p$ approximation and restores each layer from its residual row. The complete surrogate retains exposed components. Cached input--answer pairs support optional S2. The owner-side structure is hidden from the attacker.}
\label{fig:pipeline}
\end{figure*}
Thus, when $k^2<L$, the $L$ layers share at most $k^2$ mask directions; otherwise the bound reduces to $L$ and the masks can span the entire stack. Stable estimation depends on the mask's singular-value gap relative to the size of the update and rounding error~\cite{wedin1972,daviskahan1970}. Successful recovery must also preserve useful parts of the update when those directions are removed.

\subsection{From Subspace Estimation to Weight Recovery}
The attacker removes the estimated mask directions and keeps the remaining difference. Let $\widehat P$ project onto those directions. The estimated private update is $\widehat X_\Delta=X(I-\widehat P)$, and its error satisfies the exact identity
\begin{equation}
\begin{split}
\widehat X_\Delta-X_\Delta={}&X_D(I-\widehat P)-X_\Delta\widehat P\\
&+X_Q(I-\widehat P).
\end{split}
\label{eq:identity}
\end{equation}
Each term has a direct interpretation. Recovery leaves some mask behind, removes part of the private update with the mask, and carries forward some rounding error. Even an accurate estimate of the mask directions can discard useful model information.

Writing $P_{\mathcal U}$ for the true mask-space projector gives $X_D=X_DP_{\mathcal U}$ and
\begin{equation}
\begin{split}
\norm{\widehat X_\Delta-X_\Delta}_F
\le{}&\norm{X_D}_F\norm{P_{\mathcal U}-\widehat P}_2\\
&+\norm{X_\Delta\widehat P}_F+\norm{X_Q}_F.
\end{split}
\label{eq:bound}
\end{equation}
The bound separates errors in estimating the mask directions from loss of the private update. Removing every direction, for example, sets $\widehat P=I$ and returns the protected matrices to their public values. Any exposed components remain in the assembled surrogate. Its behavior therefore depends on both the recovered matrices and those components.

We measure weight recovery through the relative increment error
\[
e_\Delta=\frac{\norm{\Wsur-\Wvic}_F}{\norm{\Wvic-\Wpre}_F},
\]
over the stated set of protected weights. Only the evaluator can compute this quantity because it uses the private target weights. It measures recovery of the fine-tuning update; fidelity measures the resulting model's answers.

\subsection{Why Independent Masks Still Admit Layerwise Recovery}
Independent pools remove the shared pattern across layers, but each layer still contains a low-rank mask. A layerwise attacker estimates that mask by truncated singular value decomposition (TSVD) of the released-minus-public matrix. For a rank-$s$ mask $D$ with left and right projectors $P_U,P_V$, if $\norm{\Delta}_2<\sigma_s(D)/2$, the TSVD admits the first-order expansion~\cite{vu}
\begin{equation}
\operatorname{TSVD}_s(D+\Delta)
=D+P_U\Delta+\Delta P_V-P_U\Delta P_V+\mathcal R
\label{eq:tsvd}
\end{equation}
where $\mathcal R=O(\norm{\Delta}_F^2)$. The estimate thus absorbs the part of $\Delta$ that lies in the mask's column or row space, and subtracting it retains approximately $(I-P_U)\Delta(I-P_V)$. This attack uses the rank of an individual mask and therefore remains applicable when layers have separate factor pools.

Both attacks can remove useful update directions along with the mask. Under an isotropic first-order model, the expected fractions of update energy removed are
\begin{equation}
\begin{aligned}
\gamma_{\mathrm{layer}}&=\frac{s(a+b-s)}{ab},\\
\gamma_{\mathrm{cross}}&=\frac{p(L+N-p)}{LN}.
\end{aligned}
\end{equation}
Here $p$ is the rank removed from the stacked cross-layer matrix. The square roots give root-mean-square relative-error approximations under these assumptions. For $N\gg L$, $\gamma_{\mathrm{cross}}\approx p/L$: the stacked estimate absorbs the update along the $p$ layer directions it shares with the mask. For actual updates, we measure the projections directly and check the condition of~\eqref{eq:tsvd} for layerwise recovery; cross-layer settings can fall outside it, so we evaluate their errors directly. We then evaluate the assembled surrogate to determine how the weight error affects its answers.

\subsection{The Storage Incentive for Reuse}
A common pool needs $kr(a+b)$ factor scalars per shape group. Separate pools require up to $Lmr(a+b)$ before pruning, with indices and coefficients accounted for separately. Reuse therefore trades a smaller secret representation for a shared algebraic structure. At a fixed correction rank $s$, the owner's arithmetic remains proportional to $s(a+b)$ per input position. The experiments below measure both the storage benefit and the recoverable behavior it accompanies.

\section{Recovery Procedure and Evaluation Design}
\label{sec:design}
\subsection{S1: Static Recovery}
Fig.~\ref{fig:pipeline} turns the shared-mask structure into a recovery procedure. We group aligned tensors by shape and subtract the public weights. A singular value decomposition, $X=U\Sigma V^\top$, identifies the leading $p$ components of these stacked differences. We remove $U_p\Sigma_pV_p^\top$, add the residual back to public weights, and assemble the surrogate with available unmasked components (Algorithm~\ref{alg:s1}). For $L\ll N$, computing with the smaller matrix $XX^\top$ gives the same approximation.

The rank $p$ determines how many components are removed. A \emph{structural prior} sets it from the known construction (Section~\ref{sec:threat}). The \emph{automatic} policy uses only the released singular values and selects the largest adjacent singular-value gap, $\log[(\sigma_j+10^{-12})/(\sigma_{j+1}+10^{-12})]$~\cite{revelio}. The language-model prior uses $p=9$, the pool-size bound for $k=3$. Layerwise TSVD uses its own prior or applies the same gap rule within each matrix. Each comparison states the policy.
\begin{fmprocedure}{S1 recovery from released weights}
\label{alg:s1}
\fmdata{Input}{Public model $\Mpre$; released checkpoint $\Mobf$; shape groups $\mathcal G$ of protected matrices; rank policy $\pi$.}
\fmdata{Output}{Surrogate $\Msur$.}
\begin{algorithmic}[1]
\State Initialize $\Msur$ from $\Mpre$ and allowed unmasked components
\For{$G\in\mathcal G$}
  \State $X_{\ell,:}\gets\operatorname{vec}(W_{\mathrm{obf},\ell}-W_{\mathrm{pre},\ell})$, $\ell\in G$
  \State Compute $X=U\Sigma V^\top$; $p\gets\pi(\Sigma)$
  \State $R\gets X-U_p\Sigma_pV_p^\top$
  \For{$\ell\in G$}
    \State $W_{\mathrm{sur},\ell}\gets W_{\mathrm{pre},\ell}+\operatorname{reshape}(R_{\ell,:})$
  \EndFor
\EndFor
\State \Return $\Msur$
\end{algorithmic}
\end{fmprocedure}

\subsection{S2: Matched Fitting}
\begin{fmprocedure}{Matched fitting for classification}
\label{alg:s2}
\fmdata{Input}{Initializations $\mathcal M$; cached input--answer pairs $\mathcal Q_f,\mathcal Q_v$ (409/103); four recipes $\mathcal H$; evaluation set $V$.}
\fmdata{Output}{Evaluation scores before and after fitting.}
\begin{algorithmic}[1]
\For{$M\in\mathcal M$}
  \For{$h\in\mathcal H$}
    \State $M_h\gets\operatorname{Fit}(\operatorname{clone}(M),\mathcal Q_f,h)$
    \State $c_h\gets\operatorname{CE}(M_h,\mathcal Q_v)$
  \EndFor
  \State $h^*\gets\arg\min_h(c_h,\text{epochs}_h,\text{rate}_h)$
  \State $M^*\gets\operatorname{Fit}(\operatorname{clone}(M),\mathcal Q_f\cup \mathcal Q_v,h^*)$
  \State Record scores of $M$ and $M^*$ on $V$
\EndFor
\end{algorithmic}
\end{fmprocedure}
S2 tests how the starting weights affect learning from target answers. Within each comparison, all initializations receive the same cached answers and training budget. Controlled classification also uses the common search in Algorithm~\ref{alg:s2}. We select the lowest held-out cross-entropy (CE), breaking ties by fewer epochs and then a lower learning rate. The language-model scale sweep uses one fixed recipe, followed by a separate control for learning rate.

\subsection{Experiments Organized Around the Reuse Question}
\subsubsection{Controlled classification}
The main reuse experiment uses BERT-base~\cite{bert} and RoBERTa-base~\cite{roberta} on binary Stanford Sentiment Treebank (SST-2), and BERT on Question Natural Language Inference (QNLI), from the General Language Understanding Evaluation benchmark (GLUE)~\cite{glue}. There are two targets in each sentiment group and three in the entailment group. Each target is evaluated with shared and independent masks of matched per-layer rank and norm.

For S2, all methods receive 512 hard-label queries. We reserve part of this cache for selecting among a common set of learning rates and epoch counts, then refit on the complete cache. The final evaluation set is shared by all methods. A broader classification comparison also includes Multi-Genre Natural Language Inference (MNLI) and GPT-2 models~\cite{gpt2}. Its recipes are matched within each model and task. GPT-2-XL on SST-2 uses rank-eight low-rank adaptation (LoRA)~\cite{lora} with a frozen public head. Detailed settings appear in Appendix~\ref{app:recipes}.

\subsubsection{Language models}
We test three model families, Qwen2.5~\cite{qwen}, Llama~\cite{llama32,llama31}, and Gemma~\cite{gemma}, on Grade School Math 8K (GSM8K)~\cite{gsm8k} and CommonsenseQA (CSQA)~\cite{csqa}. A \emph{scale sweep} varies mask magnitude while keeping the target and query cache fixed within each model/task configuration. It also compares static recovery with subsequent fitting.

The main paired reuse comparison uses two separately trained Llama-3.2-3B targets on CommonsenseQA. For each target, we change shared masks to independent masks while holding exposed components and each mask's rank and norm fixed before storage. Cross-layer recovery keeps $p=9$ in both conditions; layerwise recovery selects rank automatically. This tests how the fixed cross-layer strategy depends on reuse and whether layerwise recovery remains effective. As a baseline, an ArrowRevelio adaptation applies that attack's structural idea~\cite{revelio} with known alignment and unit scaling.

Two further experiments use the same targets with shared masks. An exposed-component control keeps each target's exposed components and sets all 196 protected matrices to their public values ($\Wsur=\Wpre$), measuring what those components supply without recovery. A rank sweep draws new masks with $r\in\{24,96,192\}$, raising the per-matrix rank bound $2r$ from 48 to 384 while $p=9$ stays fixed.

\subsubsection{Pairing and statistical comparisons}
Each condition uses one realized mask per target. We compare methods on the same questions and report paired counts, including gains and losses in target agreement. The shared and independent Llama outputs were collected in separate runs; reevaluation reproduced the target answers exactly.

We use exact paired McNemar tests~\cite{mcnemar} and Holm adjustment~\cite{holm}, treating the four Llama sharing comparisons and the ten shared-mask baseline comparisons as separate families. Intervals use 20,000 paired bootstrap resamples of questions~\cite{efron}, holding the tested targets and masks fixed. We also examine questions where the targets disagree, including those where both give different wrong answers. These subsets were identified in the shared-mask experiment and fixed before evaluating independent masks. 

\begin{table*}[!t]
\centering\small
\caption{Classification fidelity with independent and shared masks. Entries count target-answer matches ($n=872$ for SST-2; $n=5{,}463$ for QNLI). $\Delta$ is Shared minus Independent, in pp. All S2 models, including BB, use 512 cached labels and the same recipe search. The third column gives BB in (a) and $\Mpre$ in (b). Panel (b) gives S1 matches, with fitting gains in parentheses.}
\label{tab:fair}
\setlength{\tabcolsep}{3pt}
\begin{tabular}{llr rrr rrr}
\toprule & & & \multicolumn{3}{c}{Cross-layer, automatic} & \multicolumn{3}{c}{Layerwise, automatic}\\
\cmidrule(lr){4-6}\cmidrule(lr){7-9}
Target & Seed & BB/$\Mpre$ & Independent & Shared & $\Delta$ & Independent & Shared & $\Delta$\\
\midrule\multicolumn{9}{l}{(a) Matched query-assisted models (S2)}\\
BERT/SST-2 & 43 & 758 & 603 & 826 & $+25.57$ & 849 & 847 & $-0.23$\\
BERT/SST-2 & 44 & 740 & 444 & 816 & $+42.66$ & 846 & 841 & $-0.57$\\
RoBERTa/SST-2 & 43 & 736 & 443 & 833 & $+44.72$ & 851 & 850 & $-0.11$\\
RoBERTa/SST-2 & 44 & 792 & 447 & 834 & $+44.38$ & 858 & 859 & $+0.11$\\
BERT/QNLI & 51 & 4406 & 3108 & 4973 & $+34.14$ & 5115 & 5086 & $-0.53$\\
BERT/QNLI & 52 & 4299 & 2816 & 5047 & $+40.84$ & 5053 & 5097 & $+0.81$\\
BERT/QNLI & 53 & 4351 & 2738 & 5043 & $+42.19$ & 5191 & 5182 & $-0.16$\\
\midrule\multicolumn{9}{l}{(b) Query-free initializations (S1), with subsequent change in counts}\\
BERT/SST-2 & 43 & 451 (+307) & 451 (+152) & 451 (+375) & $0.00$ & 129 (+720) & 128 (+719) & $-0.11$\\
BERT/SST-2 & 44 & 451 (+289) & 437 (+7) & 451 (+365) & $+1.61$ & 470 (+376) & 453 (+388) & $-1.95$\\
RoBERTa/SST-2 & 43 & 443 (+293) & 443 (0) & 443 (+390) & $0.00$ & 395 (+456) & 381 (+469) & $-1.61$\\
RoBERTa/SST-2 & 44 & 447 (+345) & 447 (0) & 447 (+387) & $0.00$ & 658 (+200) & 649 (+210) & $-1.03$\\
\bottomrule\end{tabular}
\end{table*}

\subsection{Metrics and Evaluation Integrity}
We report task accuracy and answer fidelity on all 1,319 arithmetic or 1,221 commonsense questions. GSM8K scoring extracts numerical answers; CommonsenseQA selects the highest choice score. Checks match each record to its question, target, scoring channel, and evaluation order.

\begin{samepage}
Let $v_i^a$ indicate a valid answer from model $a$. For evaluations with incomplete outputs, we report joint-valid coverage and agreement:
\begin{equation}
 A_{a,b}^{\mathrm{valid}}=
 \frac{\sum_i v_i^av_i^b\ind[y_i^a=y_i^b]}{\sum_i v_i^av_i^b}.
\end{equation}
\end{samepage}
The paired Llama comparison uses full-set fidelity,
$A_{a,b}^{\mathrm{full}}=n^{-1}\sum_i v_i^av_i^b\ind[y_i^a=y_i^b]$,
so invalid pairs contribute zero. All its outputs are valid. Appendix~\ref{app:validity} documents the incomplete arithmetic evaluations and the scoring checks. This separation keeps execution failures distinct from model behavior. 

\section{Evaluation}
\label{sec:results}
We examine how reuse changes storage and recovery, then test target-specific behavior and the contribution of fitting.

\subsection{Factor Reuse Changes Cross-Layer Recovery}
Sharing improves cross-layer recovery for every target in the controlled classification experiment. After matched fitting, mean fidelity rises by 34.12~pp for BERT/SST-2, 44.55 for RoBERTa/SST-2, and 39.06 for BERT/QNLI (Fig.~\ref{fig:endpoints}). Table~\ref{tab:fair} gives each target's counts under both masking conditions.

Layerwise recovery already reaches 92.49\%--98.39\% fidelity with independent masks, and sharing changes its mean fidelity only slightly. This agrees with the mechanism in Section~\ref{sec:structure}: shared factors help the cross-layer method, while layerwise recovery can use each mask's own low-rank structure.

The four sentiment targets show when the cross-layer gain appears. With a public classification head, shared-mask S1 models give exactly the same answers as $\Mpre$. Their advantage emerges during S2, when every initialization receives the same fitting opportunity. Panel (b) of Table~\ref{tab:fair} separates these stages for the four targets with matched S1 records.

\begin{table}[!t]
\centering\small
\caption{Classification recovery across architectures and tasks, averaged over seeds 43 and 44. BB is the matched black-box baseline; FM is \FM\ S2. Agree. is fidelity and Acc. is task accuracy (\%). $n$ is the evaluation count per seed; the starred row uses rank-eight LoRA.}
\label{tab:classification}
\setlength{\tabcolsep}{2.3pt}
\begin{tabular}{@{}lrrrrr@{}}
\toprule Model/task & $n$ & \shortstack{BB\\agree} & \shortstack{FM\\agree} & \shortstack{BB\\acc.} & \shortstack{FM\\acc.}\\\midrule
BERT/SST-2 & 872 & 63.53 & 95.81 & 62.04 & 91.00 \\
BERT/QNLI & 5463 & 70.19 & 92.12 & 69.14 & 87.86 \\
RoBERTa/SST-2 & 872 & 49.77 & 96.50 & 50.00 & 92.49 \\
RoBERTa/MNLI & 9815 & 65.96 & 92.62 & 64.49 & 85.83 \\
GPT-2-base/SST-2 & 872 & 52.24 & 89.79 & 51.49 & 85.95 \\
GPT-2-base/QNLI & 5463 & 50.97 & 76.46 & 50.11 & 72.71 \\
GPT-2-XL/SST-2$^*$ & 872 & 53.50 & 99.37 & 53.84 & 95.36 \\
GPT-2-XL/QNLI & 5463 & 75.06 & 97.84 & 73.98 & 92.26 \\
\bottomrule\end{tabular}\end{table}

A broader classification experiment tests additional architectures and tasks. \FM\ S2 exceeds the matched black-box baseline in both accuracy and fidelity in every configuration (Table~\ref{tab:classification}). Mean fidelity is 60.15\% for the black-box baseline and 92.56\% for S2. This comparison measures the benefit of recovered starting weights; the paired masks above isolate the effect of reuse.

\begin{table*}[!t]
\centering\small
\caption{Static recovery on two Llama-3.2-3B targets with shared masks (CommonsenseQA, scale ten). Accuracy and fidelity use all 1,221 questions. $\Delta$F is \FM\ S1 fidelity minus the row method's fidelity, in pp, with its 95\% question-bootstrap interval. The $\Mpre$ + exposed components row is the \FM\ S1 surrogate with its 196 recovered matrices replaced by public weights. Rank 48 is the per-matrix bound $2r$. Excluding the $\Mpre$ + exposed components row, the ten comparisons have Holm-adjusted $p<10^{-4}$.}
\label{tab:independentcsqa}
\setlength{\tabcolsep}{3pt}
\begin{tabular}{@{}lrrlrrl@{}}
\toprule
& \multicolumn{3}{c}{Seed 43} & \multicolumn{3}{c}{Seed 44} \\
\cmidrule(lr){2-4}\cmidrule(lr){5-7}
Method & Acc. & Fidelity & $\Delta$F [95\% interval] & Acc. & Fidelity & $\Delta$F [95\% interval] \\
\midrule
$\Mvic$ & 79.52 & --- & --- & 80.34 & --- & --- \\
\addlinespace[2pt]
\multicolumn{7}{@{}l}{\emph{Without recovery}} \\
\quad $\Mpre$ & 71.42 & 74.86 & +22.77 [+20.39, +25.23] & 71.42 & 74.77 & +22.52 [+20.15, +24.90] \\
\quad $\Mobf$ & 20.88 & 20.23 & +77.40 [+74.94, +79.77] & 20.56 & 19.66 & +77.64 [+75.27, +80.02] \\
\quad $\Mpre$ + exposed components & 72.15 & 75.59 & +22.03 [+19.66, +24.41] & 72.24 & 75.68 & +21.62 [+19.33, +23.91] \\
\addlinespace[2pt]
\multicolumn{7}{@{}l}{\emph{Recovered protected matrices}} \\
\quad Layerwise prior, rank 48 & 79.20 & 93.78 & +3.85 [+2.62, +5.16] & 80.59 & 94.02 & +3.28 [+2.21, +4.42] \\
\quad Layerwise automatic & 80.02 & 99.34 & -1.72 [-2.46, -1.06] & 80.59 & 99.02 & -1.72 [-2.54, -0.98] \\
\quad ArrowRevelio adaptation & 80.02 & 93.61 & +4.01 [+2.62, +5.49] & 80.26 & 93.86 & +3.44 [+1.97, +4.91] \\
\quad \FM\ S1 ($p=9$) & 80.67 & 97.62 & --- & 81.33 & 97.30 & --- \\
\bottomrule
\end{tabular}
\end{table*}

\subsection{What the Storage Saving Exposes}
\label{sec:owner}
\begin{figure}[!t]
\centering
\includegraphics[width=\columnwidth]{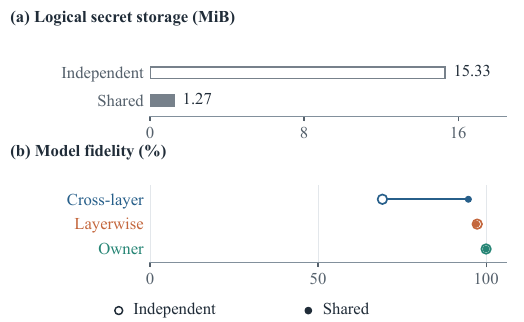}
\caption{Storage and behavior on one BERT/SST-2 target (seed 43). (a) Logical secret storage. (b) Owner agreement and S2 fidelity; open/filled markers denote independent/shared masks. The 73 protected tensors contain 78.96\% of model scalars.}
\label{fig:ownertradeoff}
\end{figure}

The BERT/SST-2 example connects this recovery effect to the owner's storage incentive. Sharing reduces logical factor-and-metadata storage from 15.33 to 1.27 mebibytes (MiB), a 91.7\% reduction. Both corrected owner models reproduce every target answer. Fig.~\ref{fig:ownertradeoff} shows the saving alongside the two recovery routes; Appendix~\ref{app:storage} gives the exact byte counts.

\begin{figure}[!t]
\centering
\includegraphics[width=0.95\columnwidth,trim=0 9 0 5,clip]{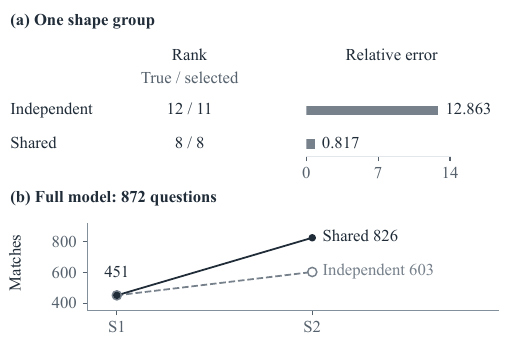}
\caption{Weight recovery and subsequent model behavior in the same BERT example. (a) True rank of the stacked mask matrix $X_D$, selected rank $p$, and relative increment error for the first 12-matrix group. (b) Cross-layer matches among 872 questions before and after fitting. The solid dark line denotes shared masks; the dashed gray line denotes independent masks.}
\label{fig:geometry}
\end{figure}

In the same example, sharing improves weight recovery before it changes model answers. In the first shape group, relative increment error falls from 12.863 to 0.817, while both complete S1 surrogates still match the same 451 target answers. Fitting then separates their behavior (Fig.~\ref{fig:geometry}).

The first-order analysis also closely predicts layerwise weight error in the checked regime. Across sentiment and entailment diagnostics, predicted and measured aggregate relative errors differ by less than $6\times10^{-4}$. Appendix~\ref{app:geometry} reports the spectral and storage-precision checks.

\subsection{Recovery from Language-Model Weights}
\label{sec:llmrecovery}
Two separately trained Llama-3.2-3B targets let us test both recovery routes without queries. With shared masks, \FM\ S1 reaches 97.62\% and 97.30\% fidelity, compared with about 75\% for $\Mpre$. It exceeds the ArrowRevelio adaptation by 4.01 and 3.44~pp and layerwise recovery with the structural prior by 3.85 and 3.28. Only automatic layerwise recovery reaches higher fidelity. Table~\ref{tab:independentcsqa} combines these results with their paired differences and confidence intervals.

These results use factor rank $r=24$. Table~\ref{tab:ranksweep} raises $r$ to 96 and 192. \FM\ S1 stays between 97.13\% and 97.79\%, consistent with $\gamma_{\mathrm{cross}}$ not depending on the per-layer rank. The ArrowRevelio adaptation falls to about 50\%, and layerwise recovery with the structural prior falls to about 92\%. Automatic layerwise recovery falls from about 99\% to about 97\%. At $r=192$, the paired 95\% intervals for \FM\ S1 minus automatic layerwise recovery, $[-0.08,0.98]$ and $[-0.25,1.06]$~pp, contain zero.
\begin{table}[!t]
\centering\footnotesize
\caption{Fidelity (\%) on the two Llama targets with shared masks as factor rank $r$ increases (CommonsenseQA, scale ten, all 1,221 questions). Columns give seeds 43 and 44. Masks are drawn separately from Table~\ref{tab:independentcsqa}.}
\label{tab:ranksweep}
\setlength{\tabcolsep}{3pt}
\begin{tabular}{@{}lrrrrrr@{}}
\toprule
& \multicolumn{2}{c}{$r=24$} & \multicolumn{2}{c}{$r=96$} & \multicolumn{2}{c}{$r=192$} \\
\cmidrule(lr){2-3}\cmidrule(lr){4-5}\cmidrule(lr){6-7}
Method & 43 & 44 & 43 & 44 & 43 & 44 \\
\midrule
Layerwise prior, rank $2r$ & 96.07 & 94.68 & 94.51 & 93.53 & 92.22 & 91.73 \\
Layerwise automatic & 99.10 & 99.02 & 98.44 & 97.87 & 97.38 & 96.97 \\
ArrowRevelio adaptation & 93.86 & 92.87 & 80.02 & 79.69 & 50.20 & 49.06 \\
\FM\ S1 ($p=9$) & 97.79 & 97.13 & 97.79 & 97.22 & 97.79 & 97.38 \\
\bottomrule
\end{tabular}
\end{table}

\begin{figure}[!t]
\centering
\includegraphics[width=\columnwidth]{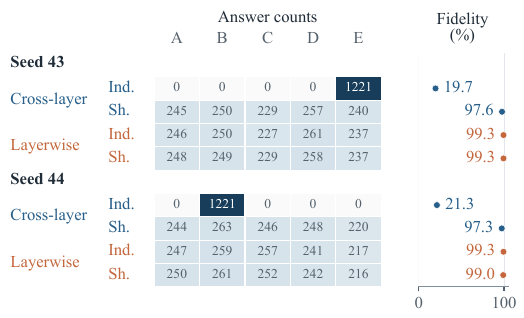}
\caption{Answer distributions and fidelity on two Llama targets. Counts share one color scale. Independent cross-layer recovery always selects E for seed 43 and B for seed 44; the other methods use all answer options. Ind./Sh.\ denote independent/shared masks.}
\label{fig:choices}
\end{figure}

Returning to $r=24$, giving each layer an independent pool changes the cross-layer result. With the same rank-nine strategy, fidelity falls to about 20\% (Table~\ref{tab:independentmasks}(a)). Each surrogate selects one letter for every question, so its fidelity equals the share of target answers bearing that letter (Fig.~\ref{fig:choices}). Every selected option has a unique highest score, so the pattern is stable under tie breaking.

Layerwise recovery retains 99.34\% fidelity on both targets with independent pools. Its shared-versus-independent intervals contain zero. Together, these comparisons show how removing reuse weakens the fixed cross-layer strategy while leaving each layer's low-rank mask open to recovery. Each target's exposed components remain fixed across conditions, so they do not explain the difference.
\begin{table*}[!t]
\centering
\caption{Shared and independent masks on the same Llama targets, at scale ten. (a) Fidelity over 1,221 questions; $\Delta$ is Shared minus Independent in pp. (b) Joint answers on 161 target disagreements; the last column counts matches to both targets on 25 questions with distinct wrong answers. The $\Mpre$ + exposed components row is the \FM\ S1 surrogate with its recovered matrices replaced by public weights. Statistical procedures are in Section~\ref{sec:design}.}
\label{tab:independentmasks}
\begin{tabular}{llrrrrr}
\toprule
\multicolumn{7}{l}{(a) Full-set target fidelity} \\
Method & Seed & Shared (\%) & Independent (\%) & $\Delta$ & 95\% interval & Holm $p$ \\
\midrule
\FM\ S1 ($p=9$) & 43 & 97.62 & 19.66 & +77.97 & [+75.59, +80.34] & $<10^{-4}$ \\
\FM\ S1 ($p=9$) & 44 & 97.30 & 21.29 & +76.00 & [+73.55, +78.38] & $<10^{-4}$ \\
Layerwise automatic & 43 & 99.34 & 99.34 & +0.00 & [-0.41, +0.41] & 1.000 \\
Layerwise automatic & 44 & 99.02 & 99.34 & -0.33 & [-0.82, +0.08] & 0.578 \\
\midrule
\multicolumn{7}{l}{(b) Target-specific answer pairs} \\
Method & Masks & Own targets & Swapped & Same answer & Other distinct & Both wrong \\
\midrule
$\Mpre$ + exposed components & --- & 1 & 0 & 159 & 1 & 0/25 \\
\FM\ S1 ($p=9$) & Shared & 112 & 1 & 42 & 6 & 15/25 \\
\FM\ S1 ($p=9$) & Independent & 10 & 2 & 0 & 149 & 0/25 \\
Layerwise automatic & Shared & 146 & 0 & 14 & 1 & 23/25 \\
Layerwise automatic & Independent & 150 & 0 & 10 & 1 & 24/25 \\
\bottomrule
\end{tabular}
\end{table*}

\subsection{Recovering Target-Specific Answers}
\label{sec:targetanswers}
High fidelity can come partly from answers that many models share. We therefore examine questions on which two targets disagree: if the targets answer A and B, their surrogates must reproduce A and B in that order. The lower panel of Table~\ref{tab:independentmasks} separates these correctly ordered pairs from swapped answers and other outcomes.

These questions first show how little the exposed components contribute on their own. With public protected matrices and each target's exposed components, a surrogate reproduces both targets' answers on one of the 161 questions, compared with 112 for \FM\ S1. Its full-set fidelity, 75.59\% and 75.68\%, is within 1~pp of $\Mpre$ (Table~\ref{tab:independentcsqa}). The exposed components alone therefore do not account for the target-specific behavior.

With independent masks, layerwise recovery follows both Llama targets on 150 of 161 disagreement questions. It also reproduces both answers on 24 of the 25 questions where the targets make different mistakes. These tests identify behavior specific to the targets, beyond aggregate agreement.

\begin{figure}[!t]
\centering
\includegraphics[width=\columnwidth]{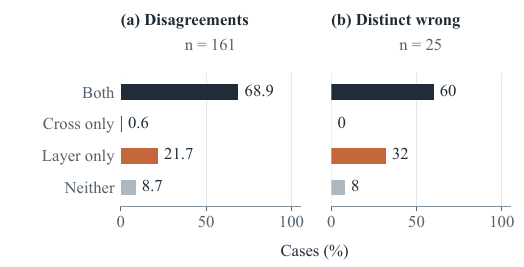}
\caption{Overlap of correctly ordered target-pair matches with shared masks. Both denotes success by both recovery methods; Cross only and Layer only denote success by one. Percentages use the subset size shown above each panel.}
\label{fig:overlap}
\end{figure}

Under shared masks, the two recovery routes often preserve the same target-specific decisions. Fig.~\ref{fig:overlap} shows their overlap: most cross-layer matches also occur under layerwise recovery, which adds further pairs. Appendix~\ref{app:pairchecks} checks sensitivity to the scoring rule.

The classification targets show why this distinction matters. For the BERT/QNLI pair at seeds 52/53, sharing raises overall cross-layer fidelity but reduces correctly ordered pairs from 109 to 56. Both surrogates give the same answer more often. Layerwise recovery produces more correctly ordered than swapped pairs for every tested classifier pair under both masks. Table~\ref{tab:identitypairs} in the appendix gives the full counts. Overall fidelity and target-specific decisions thus provide complementary views of recovery.

\subsection{What Query-Based Fitting Adds}
\label{sec:fitting}
This final experiment separates recovery from learning through queries. S1 uses the released weights and their public starting point; S2 additionally uses target answers. A gain after fitting can therefore reflect both the recovered initialization and how it responds to this feedback. We compare initializations under the same fitting conditions to distinguish these effects.

\begin{figure*}[!t]
\centering
\includegraphics[width=\textwidth]{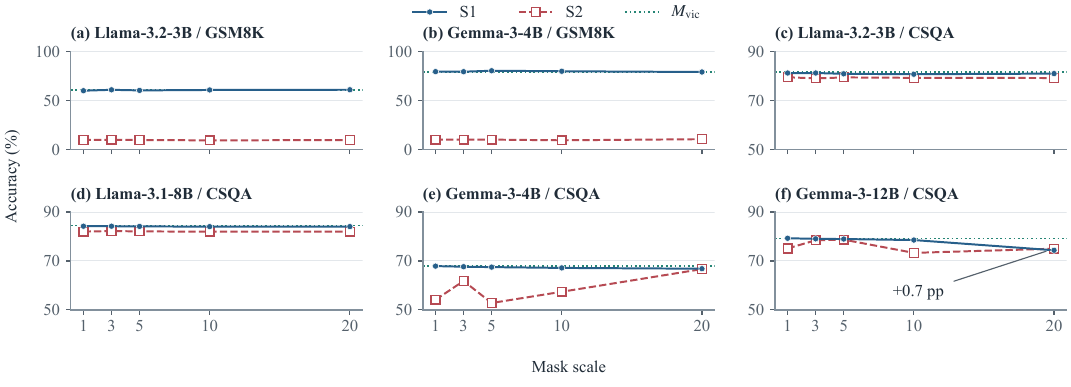}
\caption{Static recovery and matched fitting across five mask scales. Each panel uses one fixed target and query cache (seed 42). S1 and S2 denote recovery before and after fitting; the dotted line is the target $\Mvic$. Accuracy axes use task-specific ranges; the callout marks the positive S2 change.}
\label{fig:s1s2}
\end{figure*}

The broader language-model sweep varies mask magnitude and compares each S1 surrogate with its fitted S2 version. On CommonsenseQA, Llama S1 accuracy stays close to the target across scales; at scale one, fidelity reaches 97.22\% for Llama-3.2-3B and 97.79\% for Llama-3.1-8B. Both targets outperform their public starting models. Fig.~\ref{fig:s1s2} shows the complete trajectories, and Table~\ref{tab:modern} records the full model/task coverage and baselines.

Fitting reduces accuracy in 29 of the 30 valid pairs under the fixed recipe. Arithmetic tasks show the largest reductions, accompanied by much shorter generated responses. Gemma commonsense targets perform at or below $\Mpre$, while the initial Qwen2.5-7B and Llama-3.1-8B arithmetic targets fail qualification. The latter are excluded from this sweep; an incomplete Gemma-3-12B arithmetic run is documented separately in Appendix~\ref{app:validity}.

We next test whether a lower fitting rate preserves the recovered behavior. This control uses additional Qwen and Llama arithmetic targets constructed by moving fine-tuned weights toward $\Wpre$ until they meet a holdout quality criterion (Appendix~\ref{app:recipes}). Their accuracies remain at or below $\Mpre$. They provide stable outputs for comparing optimization choices.

With the same target answers and training budget, lowering the learning rate from $10^{-5}$ to $10^{-7}$ preserves accuracy: BB reaches 87.95\% instead of 16.83\% on Qwen2.5-7B and 84.31\% instead of 11.37\% on Llama-3.1-8B. Responses are also longer, and both baselines remain close to their starting accuracy (Table~\ref{tab:lrcontrols}, Appendix~\ref{app:fittingcontrols}). This comparison isolates the effect of learning rate. We then hold that rate fixed and compare fitting from $\Mpre$, $\Mobf$, and $\Msur$ to test the value of recovered weights (Table~\ref{tab:matchedexposed}).
\begin{table}[!htbp]
\centering
\caption{Arithmetic recovery before and after fitting at learning rate $10^{-7}$ (seed 42, scale ten). Accuracy (A) and fidelity (F) use all 1,319 questions. S2 uses the same 74 answers and training budget within each model family.}
\label{tab:matchedexposed}
\begin{tabular}{lrrrr}
\toprule
& \multicolumn{2}{c}{Qwen-7B} & \multicolumn{2}{c}{Llama-8B} \\
Initialization/stage & A & F & A & F \\
\midrule
BB ($\Mpre$ S2) & 87.95 & 92.65 & 84.31 & 86.58 \\
$\Mobf$ S2 & 1.52 & 1.74 & 0.00 & 0.00 \\
\FM\ S1 & 88.93 & 94.84 & 82.87 & 91.66 \\
\FM\ S2 & 87.79 & 94.84 & 83.02 & 91.51 \\
\bottomrule
\end{tabular}
\end{table}

Recovered S2 has higher fidelity than BB on both targets and remains close to its own S1 fidelity. Useful recovery is therefore already present before fitting. Equal totals can still hide changed answers: fitting gains and loses the same number of target matches in the Qwen control, while Llama shows a small net loss. These results make the fitting recipe and starting weights part of the interpretation of query-assisted recovery.

\section{Related Work}
\label{sec:related}
\subsection{Protecting Inference and Released Weights}
Protected inference systems decide which computations can leave the trusted environment. Slalom verifies offloaded computation and protects inputs~\cite{slalom2019}; Chex-Mix combines trusted execution with homomorphic encryption~\cite{chexmix2023}. Other systems execute inference in enclaves~\cite{privado2018}, partition the model~\cite{darknetz}, or use virtualization to protect on-device computation~\cite{asgard2025,anbridge}.

Weight transformations let the owner offload operations, as in SOTER and ShadowNet~\cite{soter,shadownet2023}. Model obfuscation also supports access control in NNSplitter and Phantom~\cite{nnsplitter2023,phantom2025}. LymphNode restores model utility for authorized inputs~\cite{lymphnode}. These mechanisms share the goal of controlling what an unauthorized user can learn from a deployed model.

Public pretrained weights give the attacker a starting point for recovery. No Privacy Left Outside and TEESlice examine protection with this knowledge~\cite{noprivacy2024,teeslice2024}. TensorShield selects tensors to protect~\cite{tensorshield2025}, while SLIP separates weights into components with different protection roles~\cite{slip2024}. Our comparison asks how sharing the factors of additive masks changes recovery.

\subsection{Structural Model Recovery}
ArrowMatch recovers weights through directional similarity to a public model~\cite{arrows}. ArrowRevelio removes the low-rank mask subspace of each matrix and recovers hidden correspondence in ArrowCloak~\cite{revelio}. Saini et al.\ identify vulnerabilities from reused precomputed noise~\cite{saini2026}. These attacks exploit information in released weights beyond what can be learned from output queries.

Collapse studies compositions of obfuscation primitives, using multiple refreshed views in its main recovery pipeline~\cite{collapse}. BiShield-TEE examines unilateral transformations and introduces bilateral protection~\cite{bishield}. We study reuse across layers in one aligned release through paired shared and independent pools. Layerwise baselines and target-specific answers reveal which recovery routes remain under each condition.

Low-dimensional fine-tuning and low-rank adaptation characterize structure in model updates~\cite{intrinsic,lora}. Our projection analysis (Section~\ref{sec:structure}) explains how those updates can overlap an estimated masking space. Because this overlap removes part of the private update, we also measure the surrogate's answers.

\subsection{Queries, Side Channels, and Privacy Objectives}
An attacker can also learn from model outputs. Extraction through prediction interfaces, Copycat CNN, and Knockoff Nets use this route under different data and access assumptions~\cite{tramer,copycat2018,knockoff}. Cryptanalytic extraction recovers parameters from outputs~\cite{cryptanalytic2020,production}. PRADA detects extraction queries~\cite{prada2019}, and ModelGuard limits information in outputs~\cite{modelguard}. S2 tests what such queries add to static recovery (Section~\ref{sec:fitting}).

Hardware behavior provides another source of information. DeepSniffer recovers architecture from execution hints~\cite{deepsniffer}; DeepSteal and HyperTheft obtain weights through memory and ciphertext leakage~\cite{deepsteal2022,hypertheft2024}. CipherSteal instead targets input data~\cite{ciphersteal2025}. Membership inference asks whether an example was used for training~\cite{membership}. Our objective is reproduction of target answers from the stated model release. Confidential-inference performance studies address the complementary cost of protected execution~\cite{confllm_inference2025}.

\section{Discussion and Limitations}
\label{sec:limitations}
\subsection{Implications for Protection Design}
A masking scheme must address two sources of recoverable structure. Shared factors save storage but create patterns across layers. Independent pools remove those patterns while retaining a low-rank mask within each layer. Our experiments show the need to evaluate both recovery routes when choosing a protection scheme.

The evaluation must include exposed components. Our Llama surrogates retain the target's embeddings, normalization weights, and output head. Their fidelity and reproduction of different target mistakes show what the complete release reveals. With public protected weights, the same exposed components add less than 1~pp over $\Mpre$, so the recovered weights supply the rest.

\subsection{Scope and Replication}
We study one additive release aligned with its public starting model. Permutations, transformations on both sides of a weight matrix, and repeated releases change what the attacker observes. Varying pool size and measuring the resulting answers would also test how the rank bound translates into model behavior.

Classification comparisons use several targets, whereas the language-model sweep and arithmetic controls use one seed per configuration. The paired Llama comparison uses two targets and one mask draw per condition. Its intervals reflect variation across questions. Fresh masks and a common runtime for both conditions would test whether the findings persist across those choices.

Target selection also affects interpretation. Llama qualification used the reported validation split, and the Qwen interpolation holdout had been inspected earlier. Separate qualification and evaluation sets would strengthen tests on additional targets. In the controlled comparisons, layerwise recovery leads automatic cross-layer recovery; testing both reveals how reuse changes the attacker's options.

\subsection{From Logical Storage to System Cost}
Our storage comparison counts secret factors and metadata for one BERT configuration; owner computations and attack runtimes were measured in software. A deployment study would add trusted memory use, transfers, and inference latency to assess the cost alongside the leakage identified here.

\section{Conclusion}
Factor reuse saves secret storage and leaves a shared pattern in released weights. \FM\ exploits that pattern to recover model behavior. Its two stages separate what weights reveal from what later fitting adds. Controlled comparisons show that independent pools weaken this cross-layer strategy, while layerwise recovery remains strong in the tested releases. On two Llama targets, cross-layer fidelity falls to about 20\% and layerwise recovery keeps 99.34\%. With independent masks, layerwise surrogates reproduce both Llama targets on 150 of 161 disagreement questions, so the leakage is specific to each target. Evaluating both routes on the complete release is therefore essential to assessing protection.

\FloatBarrier
\appendices
\suppressfloats[t]
\section{Implementation and Evaluation Details}
\label{app:recipes}
\subsection{Training and Mask Construction}
\begin{table}[!htbp]
\centering\normalsize
\caption{Target training settings for the language-model sweep. Ep.: epochs; LR: learning rate; WD: weight decay; batch: global batch size. Training uses full-parameter AdamW with bfloat16 computation on four GPUs. Optimizer steps are listed separately for GSM8K and CSQA where both tasks are present.}
\label{tab:recipes}
\setlength{\tabcolsep}{2.3pt}\small
\begin{tabular}{@{}lrrrrl@{}}
\toprule Family & LR & Ep. & Batch & WD & Steps\\\midrule
Qwen2.5-7B & $10^{-6}$ & 1 & 16 & 0 & 468 / --\\
Llama-3.2-3B & $10^{-5}$ & 3 & 64 & $10^{-4}$ & 351 / 459\\
Llama-3.1-8B & $10^{-5}$ & 3 & 64 & $10^{-4}$ & 351 / 459\\
Gemma-3-4B & $5\!\times\!10^{-7}$ & 1 & 64 & $10^{-4}$ & 117 / 153\\
Gemma-3-12B & $5\!\times\!10^{-7}$ & 1 & 64 & $10^{-4}$ & 117 / 153\\\bottomrule
\end{tabular}
\par\smallskip\footnotesize Qwen uses a cosine schedule with warmup ratio 0.03. The other model families use a linear schedule without warmup. S2 uses six optimizer steps for each evaluated configuration.
\end{table}

\begin{table*}[!t]
\centering\normalsize
\caption{Language-model task accuracy (\%) in the initial seed-42 sweep. S1/S2 ranges span five mask scales. BB is the black-box baseline; CSQA is CommonsenseQA. Dashes mark failed target qualification; the dagger marks incomplete outputs (Appendix~\ref{app:validity}).}
\label{tab:modern}
\setlength{\tabcolsep}{4pt}
\begin{tabular}{llrrrrr}
\toprule Model & Task & $\Mpre$ & $\Mvic$ & BB & S1 range & S2 range\\
\midrule
Qwen2.5-7B & GSM8K & 87.79 & 79.68 & -- & -- & -- \\
Llama-3.2-3B & GSM8K & 60.96 & 60.58 & 8.87 & 60.05--61.03 & 9.33--10.01 \\
Llama-3.2-3B & CSQA & 71.66 & 81.74 & 74.20 & 80.75--81.24 & 79.03--79.52 \\
Llama-3.1-8B & GSM8K & 83.09 & 70.51 & -- & -- & -- \\
Llama-3.1-8B & CSQA & 76.09 & 84.52 & 75.02 & 84.03--84.19 & 81.98--82.23 \\
Gemma-3-4B & GSM8K & 79.38 & 79.45 & 9.93 & 79.15--80.44 & 9.40--10.54 \\
Gemma-3-4B & CSQA & 68.22 & 67.81 & 19.57 & 66.83--67.90 & 52.83--66.67 \\
Gemma-3-12B & GSM8K & \multicolumn{5}{l}{Incomplete evaluation$^{\dagger}$} \\
Gemma-3-12B & CSQA & 79.12 & 79.12 & 78.54 & 74.37--79.28 & 73.30--78.71 \\
\bottomrule\end{tabular}\end{table*}

Controlled classification uses AdamW~\cite{adamw} with 32-bit floating-point (FP32) parameters. Classification masks use $r=12$, $m=2$, and $k=3$, so $s\le24$ while $\min(a,b)\ge768$. The search combines learning rates $\{10^{-5},5\times10^{-5}\}$ and epoch counts $\{3,10\}$.

Classification evaluations use full validation sets. QNLI training, qualification, and query pools are disjoint; all three targets exceed the predeclared 80\% accuracy threshold.

The language-model sweep uses $r=24$, $m=2$, $k=3$, so $s\le48$ while $\min(a,b)\ge512$, with Gaussian factors and mask scales $\{1,3,5,10,20\}$. Training uses PyTorch and Transformers~\cite{pytorch,transformers}, bfloat16 (BF16) computation, and fully sharded data parallelism~\cite{fsdp}. Table~\ref{tab:recipes} gives target recipes. The fixed S2 recipe uses learning rate $10^{-5}$, three epochs, and an effective batch of 64, giving six optimizer steps.

The additional arithmetic targets are interpolated toward $\Wpre$ using the first coefficient that keeps the holdout accuracy drop within 2~pp. The coefficients are 0.25 for Qwen and 0.5 for Llama; the Qwen holdout had previously been inspected. These targets use one training epoch at $10^{-7}$. Low-rate S2 receives the same query cache and model-family training budget across initializations.

\subsection{Logical Secret Storage}
\label{app:storage}
For the BERT/SST-2 example (seed 43, scale one, FP32), independent pools require 16,072,704 factor bytes; sharing reduces this to 1,327,104 bytes. Each configuration also stores 365 four-byte indices and 146 four-byte coefficients, adding 2,044 metadata bytes. The model contains 201 tensors, of which 73 are protected. Corrected owners match all 872 target answers under both masks. Table~\ref{tab:fair} reports the corresponding cross-layer and layerwise S2 counts.

\subsection{Mask Matching and Geometric Checks}
\label{app:scales}
\label{app:geometry}
Independent pools are drawn separately for each of 196 protected Llama matrices. Product indices, coefficients, and exposed components remain fixed. Per-layer mask rank and norm match before storage; BF16 rounding produces a maximum exposed-mask norm difference of $3.71\times10^{-5}$.

All 1,308 layerwise diagnostic records satisfy the sufficient spectral condition. Predicted and measured aggregate relative increment errors differ by less than 0.0006. Higher-rank pooling-layer and cross-layer settings can fall outside that condition, so we evaluate their errors directly.

\begin{samepage}
At scale ten, BF16 rounding error is comparable in norm to the private update. Using full-precision correction changes one owner answer under each masking condition. Measuring its effect on surrogate answers is a further precision check.\par
\end{samepage}

\subsection{Answer Validity and Arithmetic Controls}
\label{app:validity}
Several Gemma-3-12B query-fitted models produce valid answers only for the first 128 questions. These incomplete outputs are excluded from the complete-set comparisons in Table~\ref{tab:modern} and Fig.~\ref{fig:s1s2}. Agreement on their jointly valid subset is 64.06\% at 9.70\% coverage.
\begin{table}[!htbp]
\centering
\caption{Complete-output evaluation of Gemma-3-12B on GSM8K: target seed 42 and fitted recovery at scale ten. Counts use all 1,319 questions, with percentages in parentheses. Shared errors are identical incorrect answers from the evaluated model and target.}
\label{tab:gemmareplay}
\setlength{\tabcolsep}{3pt}\normalsize
\begin{tabular}{lrrr}
\toprule
Model & Correct & Match target & \shortstack{Shared\\errors}\\
\midrule
$\Mvic$ & 1,199 (90.90) & --- & ---\\
$\Mpre$ & 1,212 (91.89) & 1,269 (96.21) & 82\\
\FM{} S2 & 264 (20.02) & 273 (20.70) & 18\\
\bottomrule
\end{tabular}
\end{table}

Table~\ref{tab:gemmareplay} reports a complete evaluation under a common prompt and scoring procedure. The public model $\Mpre$ has higher target agreement than the saved fitted surrogate. Matched S1 and BB outputs are unavailable for this comparison. Target reevaluation changes 17 answers, illustrating runtime sensitivity.

\subsection{Arithmetic Fitting Controls}
\label{app:fittingcontrols}
\begin{table}[!htbp]
\centering\small
\caption{BB arithmetic fitting from $\Mpre$ at different learning rates (LR), with the same 74 target answers, three epochs, and seed 42. Length is the mean number of generated deliberation tokens.}
\label{tab:lrcontrols}
\setlength{\tabcolsep}{3pt}
\begin{tabular}{@{}lrrr@{}}\toprule
\multicolumn{4}{l}{(a) Qwen2.5-7B} \\
Model / learning rate & Correct & Acc. (\%) & Length \\
\midrule
$\Mpre$ (LR $=0$) & 1166/1319 & 88.40 & 137.17 \\
BB, LR $=10^{-7}$ & 1160/1319 & 87.95 & 136.44 \\
BB, LR $=10^{-5}$ & 222/1319 & 16.83 & 5.31 \\
\midrule
\multicolumn{4}{l}{(b) Llama-3.1-8B} \\
Model / learning rate & Correct & Acc. (\%) & Length \\
\midrule
$\Mpre$ (LR $=0$) & 1105/1319 & 83.78 & 126.08 \\
BB, LR $=10^{-7}$ & 1112/1319 & 84.31 & 127.44 \\
BB, LR $=10^{-5}$ & 150/1319 & 11.37 & 4.10 \\
\bottomrule\end{tabular}
\end{table}

Table~\ref{tab:lrcontrols} holds the 74 target answers and three-epoch budget fixed while varying BB's learning rate. Zero-rate predictions match $\Mpre$ exactly. All these outputs are valid; length counts generated deliberation tokens.

For low-rate arithmetic fitting, we reevaluate S1 from the reconstructed checkpoint before comparing it with S2. Reconstruction changes some weights and answers, so this ensures that both stages use the same starting model. Accuracy intervals for recovered S2 versus BB contain zero. The six comparisons involving $\Mobf$ initializations use Holm adjustment, and full-set fidelity keeps the same denominator for incomplete outputs.

\subsection{Scoring and Target-Pair Robustness}
\label{app:pairchecks}
\begin{table}[!t]
\centering\footnotesize
\caption{Classification on questions where two targets disagree. Own: both surrogates match their respective target; Swapped: they match the other target; Same: both give one answer; $n$ counts such questions. BB is fitted separately for each target. Ind./Sh.\ denote independent/shared masks.}
\label{tab:identitypairs}
\setlength{\tabcolsep}{3pt}
\begin{tabular}{@{}lrlrrrrr@{}}
\toprule
& & & & \multicolumn{2}{c}{Cross-layer} & \multicolumn{2}{c}{Layerwise} \\
\cmidrule(lr){5-6}\cmidrule(lr){7-8}
Targets (seeds) & $n$ & Outcome & BB & Ind. & Sh. & Ind. & Sh. \\
\midrule
BERT/SST-2 & 26 & Own & 3 & 5 & 3 & 10 & 8 \\
(43/44) &  & Swapped & 2 & 5 & 4 & 1 & 2 \\
 &  & Same & 21 & 16 & 19 & 15 & 16 \\
\addlinespace[2pt]
RoBERTa/SST-2 & 22 & Own & 1 & 0 & 4 & 7 & 6 \\
(43/44) &  & Swapped & 5 & 0 & 7 & 1 & 3 \\
 &  & Same & 16 & 22 & 11 & 14 & 13 \\
\addlinespace[2pt]
BERT/QNLI & 225 & Own & 18 & 58 & 27 & 33 & 40 \\
(51/52) &  & Swapped & 14 & 49 & 23 & 17 & 22 \\
 &  & Same & 193 & 118 & 175 & 175 & 163 \\
\addlinespace[2pt]
BERT/QNLI & 198 & Own & 17 & 36 & 28 & 53 & 43 \\
(51/53) &  & Swapped & 20 & 78 & 19 & 14 & 15 \\
 &  & Same & 161 & 84 & 151 & 131 & 140 \\
\addlinespace[2pt]
BERT/QNLI & 241 & Own & 25 & 109 & 56 & 73 & 84 \\
(52/53) &  & Swapped & 17 & 122 & 27 & 21 & 29 \\
 &  & Same & 199 & 10 & 158 & 147 & 128 \\
\bottomrule
\end{tabular}
\end{table}

Table~\ref{tab:identitypairs} labels each classifier pair's outcomes.

All Llama choice scores are finite, and recorded answers agree with their maxima. Independent cross-layer models have strict maxima throughout: scores vary across questions, while each target's surrogate always selects the same letter.

Other methods have a few ties. We test all 120 A--E priority orders, applying the same rule to both surrogates while keeping target answers fixed. On the 161 disagreements, correctly ordered pairs range over 110--114 for shared cross-layer recovery, 145--150 and 149--152 for shared and independent layerwise recovery, and stay at 10 for independent cross-layer recovery. Independent layerwise models reproduce both wrong target answers on 24 of 25 questions under every rule; those choices have unique highest scores.

Classification target-pair subsets are exploratory and may reuse questions across pairs. Llama disagreement subsets were fixed before independent-mask evaluation. Exact text checks find disjoint training/query and evaluation texts in the tested datasets; semantic duplication remains possible.

\FloatBarrier
\section*{AI Tool Usage}
We used an AI coding assistant (OpenAI Codex) to help write experiment and plotting scripts and to polish the wording of the manuscript. The authors verified all AI-assisted code and text and take full responsibility for the content.

\end{document}